\documentclass[%
 reprint,
superscriptaddress,
 noeprint,
 amsmath,amssymb,
 aps, prl
]{revtex4-2}

\usepackage{graphicx}%
\usepackage{dcolumn}%
\usepackage{bm}%
\usepackage{xcolor} 

\usepackage{siunitx}
\DeclareSIUnit\bohr{\text {\ensuremath {a}}_{0}}
\DeclareSIUnit\gauss{\text{G}}
\usepackage{xspace}
\usepackage{braket}
\usepackage{placeins}

\usepackage{tikz}
\DeclareRobustCommand*\circled[1]{\tikz[baseline=(char.base)]{
            \node[shape=circle,draw,inner sep=1pt] (char) {#1};}}

\newcommand{\Cs}{$^{133}$Cs\xspace}
\newcommand{\Li}{$^6$Li\xspace}

\usepackage{hyperref}

\begin{document}
\preprint{APS/123-QED}

\title{The Tasaki--Crooks fluctuation theorem for the heavy Fermi polaron}

\
\author{Tobias Krom}%
\thanks{These authors contributed equally to this work.}
\author{Michael Rautenberg}
\thanks{These authors contributed equally to this work.}
\affiliation{%
 Physikalisches Institut, Universität Heidelberg, 69120 Heidelberg, Germany
}%
\author{Olivier Bleu}
\author{Eugen Dizer}
\affiliation{
 Institut für Theoretische Physik, Universität Heidelberg, 69120 Heidelberg, Germany
}%
\author{Eleonora Lippi}
\thanks{present address: Department of Physics and Research Center OPTIMAS, RPTU University Kaiserslautern-Landau, 67663 Kaiserslautern, Germany}
\affiliation{%
 Physikalisches Institut, Universität Heidelberg, 69120 Heidelberg, Germany
}%
\author{Tilman Enss}
\author{Richard Schmidt}
\author{Manfred Salmhofer}
\affiliation{
 Institut für Theoretische Physik, Universität Heidelberg, 69120 Heidelberg, Germany
}%

\author{Lauriane Chomaz}
\author{Matthias Weidemüller}%
\email{weidemueller@uni-heidelberg.de}
\affiliation{%
 Physikalisches Institut, Universität Heidelberg, 69120 Heidelberg, Germany
}%

\date{\today}

\begin{abstract}
We demonstrate the Tasaki–Crooks fluctuation theorem for heavy Fermi polarons formed by cesium impurities in a degenerate lithium Fermi gas.
This theorem connects the work distributions of forward and time-reversed processes through the free-energy difference between their initial equilibrium states. Injection and ejection spectroscopy of the Fermi polaron are identified with the forward and backward processes, respectively. The measured work distributions satisfy the theorem across a broad range of interactions.
Using the theorem, we extract the polaron free energy and find agreement with static-impurity theory. Our results establish the Tasaki–Crooks theorem as a means to access the equation of state of a many-body system.
\end{abstract}

\maketitle

Fluctuation theorems such as the Crooks relation \cite{Crooks1999_Entropy} and its integrated version, the Jarzynski equality \cite{Jarzynski1997_Nonequilibrium}, connect the statistics of work and entropy production in nonequilibrium processes to equilibrium free-energy differences. They are among the few exact relations in nonequilibrium statistical physics and provide exact constraints on behavior arbitrarily far from equilibrium that reduce to the second law of thermodynamics on average \cite{Campisi_RMP2011, Seifert2012_Stochastic}.
The Crooks theorem was originally formulated for classical systems \cite{Crooks1999_Entropy}, and it was later shown to follow from a more general entropy production theorem~\cite{Seifert2005_Entropy}. 
It has been applied to a large variety of classical settings in stochastic thermodynamics \cite{Ciliberto2017_Experiments}, providing model-independent access to the free energy, a key thermodynamic quantity.
The Crooks theorem was subsequently extended to quantum systems \cite{Tasaki2000_Jarzynski, Talkner2007_Tasaki}, where it is commonly referred to as the Tasaki--Crooks fluctuation theorem (TCFT) \cite{Campisi_RMP2011}. This result was later shown to hold in more general settings \cite{Campisi2009_Fluctuation, Cohen2012_Straightforward}, relying primarily on time-reversal symmetry with no restrictions on the nature of the environment and the coupling between system and environment.

In this work we demonstrate the TCFT for a Fermi polaron, a paradigmatic quantum many-body state in which an impurity is dressed by excitations of the surrounding Fermi sea \cite{Landau1957_Theory}. This dressing gives rise to a quasiparticle with renormalized properties~\cite{Parish2025_Fermi, Massignan2026_Polarons}.
Accessing the TCFT experimentally in such a genuine quantum many-body system, where the notion of work statistics must be reconciled with a continuum of many-body excitations and strong correlations, is conceptually challenging.
This demonstration is facilitated by realizing a two-point-measurement scheme \cite{Talkner2007_Fluctuation} using injection and ejection spectroscopy for various impurity-Fermi-sea interactions \cite{Heyl2012_Crooks, Liu2020_RadioFrequency}. %
While this work focuses on thermodynamic quantities, the accompanying Article \cite{KromRautenberg2026_spectroscopy} uses the same data to characterize the heavy Fermi polaron through its spectral properties and compares these with different many-body theories.

\begin{figure*}[!t]
    \centering
    \includegraphics[width=0.93\linewidth]{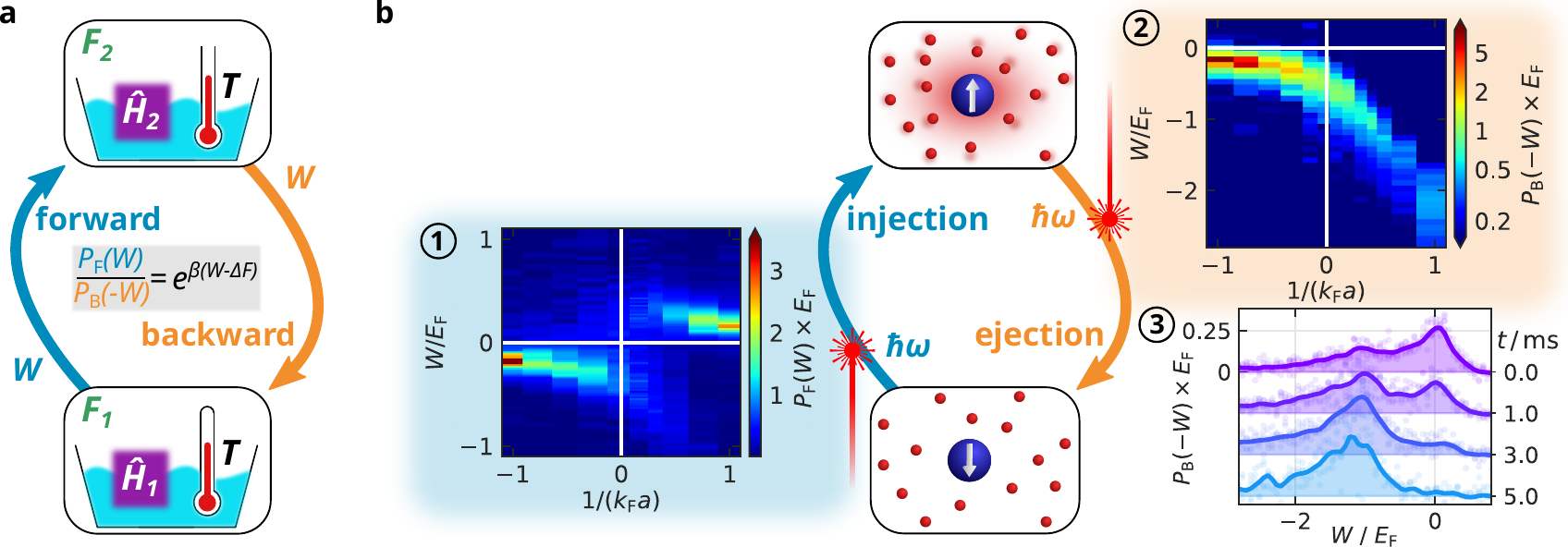}
    \caption{
    The Tasaki--Crooks fluctuation theorem (TCFT) and its realization in a polaron experiment. (\textbf{a}) Illustration of the TCFT for two configurations described by Hamiltonians $\hat{H}_1$ and $\hat{H}_2$, with two associated Gibbs states, both at the same temperature $T$. Two processes are considered, each starting from the Gibbs state of one configuration and driving it into the other by changing $\hat{H}_1$ to $\hat{H}_2$, or vice-versa. The TCFT relates the distributions of work $W$ of the forward and backward processes, $P_\mathrm{F}(W)$ and $P_\mathrm{B}(-W)$, to the free energy difference $\Delta F = F_2 - F_1$ of the two Gibbs states.
    (\textbf{b}) Illustration of the polaron experiment, consisting of a heavy impurity (blue) immersed in a degenerate Fermi gas (red). The two Hamiltonians are identified with the two scenarios of the impurity either not interacting with the surrounding fermions (bottom, $\ket{\downarrow}$) or strongly interacting (top, $\ket{\uparrow}$). Experimentally, we can switch between these two configurations by spectroscopically transferring the impurity between two internal states $\ket{\downarrow}$ and $\ket{\uparrow}$. 
    We identify the work with the energy of the spectroscopy photon $W = \hbar\omega$, and forward and backward processes with injection ($\lvert\downarrow\rangle\to\lvert\uparrow\rangle$) and ejection ($\lvert\uparrow\rangle\to\lvert\downarrow\rangle$) of the impurity, respectively \cite{Heyl2012_Crooks}.
    The measured spectra are shown as a function of impurity-bath interactions $1/(k_\mathrm{F}a)$ for injection \circled{1} and ejection \circled{2}.
    The relaxation of the system into its thermal equilibrium state is shown by the series of ejection spectra (vertically shifted for clarity) for different holding times $t$ in the interacting state at $1/(k_\mathrm{F}a)=\num{0.48(5)}$ \circled{3}.  
    }
    \label{fig:introduction}
\end{figure*}

The situation considered by Crooks and later works \cite{Seifert2012_Stochastic, Binder2018_Thermodynamics, Seifert2025_book_stoch} involves two configurations described by the Hamiltonians $\hat{H}_1$ and $\hat{H}_2$, as  illustrated in Fig.~\ref{fig:introduction}a. The initial state is prepared in thermal equilibrium with a heat bath at the temperature $T$, realizing a Gibbs state. A \textit{forward} protocol brings the system from $\hat{H}_1$ to $\hat{H}_2$ by performing work $W$, while the \textit{backward} protocol implements the time-reversed transition from $\hat{H}_2$ back to $\hat{H}_1$. The work $W$ is defined to be positive when it increases the energy of the system. The Crooks fluctuation theorem states that the ratio of the probability $P_\mathrm{F}(W)$ of observing work $W$ in the forward process to the probability $P_\mathrm{B}(-W)$ of observing the opposite work in the backward process is given by
\begin{equation}
    \frac{P_\mathrm{F}(W)}{P_\mathrm{B}(-W)} = e^{\beta (W - \Delta F)} \;.
    \label{eq:crooks}
\end{equation}
Here, $\beta = 1/(k_\mathrm{B}T)$ with the Boltzmann constant  $k_\mathrm{B}$ and $\Delta F = F_2 - F_1$ is the free-energy difference between the equilibrium states associated with $\hat{H}_2$ and $\hat{H}_1$. %
The ratio in Eq.~\eqref{eq:crooks} also describes the entropy production $\Delta \Sigma = \Delta S -  Q/T= (W - \Delta F)/T$ which quantifies the additional entropy generated when the protocol is driven irreversibly, i.e., when $W \neq \Delta F$ \cite{Landi2021_Irreversible}. Here, $\Delta S$ is the entropy change and $Q$ the absorbed heat.

The central challenge in demonstrating the Crooks relation experimentally is to  identify a system in which macroscopic thermodynamic quantities, such as free energy and work, can be consistently related to an underlying microscopic theory. The first demonstration was performed for a classical system in an RNA-folding experiment \cite{Collin2005_Verification}. In that study, the measured mechanical work distribution related to single-molecule pulling was analyzed to extract the equilibrium free energy, and consistency was found with a microscopic, experimentally parameterized thermodynamic calculation. An experimental study in the quantum regime is conceptually more challenging, as a consistent definition of work is required \cite{Talkner2007_Fluctuation,Talkner2007_Tasaki} and the corresponding probability functions need to be accessible experimentally. Various proposals for observing quantum fluctuation relations have been developed for different physical systems ranging from single ions to engineered spin qubits
\cite{Huber2008_Employing,Campisi_RMP2011, Heyl2012_Crooks,Dorner2013_Extracting,Mazzola2013_Measuring}%
. So far, the TCFT has been experimentally tested for an isolated spin-$1/2$ system \cite{Batalhao2014_Experimental} and two correlated spins-$1/2$ \cite{Micadei2021_Experimental}%
. 
Extensions of fluctuation theorems have also been explored, e.g. in trapped ions \cite{Murpetit2018_Revealing}, photonic coherent states \cite{Bellini2022_Demonstrating} or entangled photon pairs \cite{Li2025_Experimental}.
The question arises whether the TCFT can be experimentally accessed in a closed, strongly interacting quantum many-body system. In this work, we 
realize the TCFT for a Fermi polaron, i.e. an impurity strongly coupled to a Fermi sea.

\begin{figure}[h!]
    \centering
    \includegraphics[width=\linewidth]{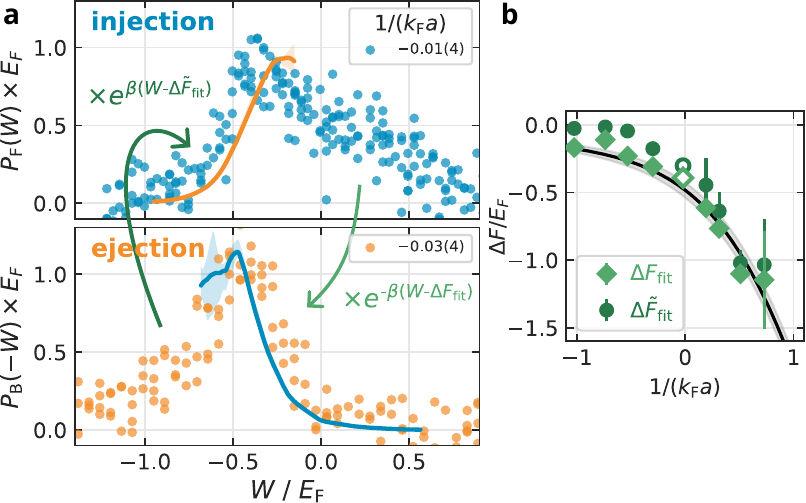}
    \caption{Demonstration of the Tasaki--Crooks fluctuation theorem.
    (\textbf{a}) The \textit{injection} spectrum (top) is directly compared with the \textit{ejection} spectrum (bottom). Each data point in panel a corresponds to a single experimental realization.
    Multiplying the smoothed injection spectrum by a factor $\mathrm{exp}[-\beta(W-\Delta F_\mathrm{fit})]$ results in the blue line in the lower panel, %
    with $\Delta F_\mathrm{fit}$ as a global fit parameter. 
    Similarly, multiplying the ejection distribution by $\mathrm{exp}[+\beta(W-\Delta \tilde{F}_\mathrm{fit})]$ results in the orange line in the upper panel.
    We have limited the transformation between the two distributions to the region where the measured probabilities are  sufficiently large to provide an adequate signal-to-noise ratio. 
    The shaded areas mark the uncertainty range of one standard deviation, including the scatter of the measured spectrum and the uncertainty of the temperature~\cite{supmat_thermo}. 
    (\textbf{b}) We show the values of the extracted free energy differences for several interaction strengths $1/(k_\mathrm{F}a)$, where open markers correspond to the data shown in (a). The error bars contain the aforementioned uncertainties and additionally account for varying the region of data processing~\cite{supmat_thermo}. %
    The results are compared to theoretical calculations for an infinitely heavy impurity at the temperature $T=0.2\,T_\mathrm{F}$ (black line).
    The gray bands represent the family of curves obtained for different Fermi energies $E_\mathrm{F}$ within the experimental uncertainty.
    }
    \label{fig:thermodyn} 
\end{figure}

Within the framework of the TCFT, Eq.~\eqref{eq:crooks}, we identify injection and ejection of the impurity as the forward and backward processes, respectively, as proposed in Ref.~\cite{Heyl2012_Crooks}, cf. Supplemental Material (SM)~\cite{supmat_thermo}. 
\nocite{Chen2026_Emergence, Knap2012_TimeDependent, Wang2023_Functional, Drescher2024_Bosonic, Massignan2005, Gievers2024_Probing, Yu2010, YuPethick2012, Paredes2024_Interactions, Levinsen2026_Role, Massignan2012_Polarons, Fumi1955, Combescot2007_Normal, Petrov2003, Chen2025_MassGap}
In this setting, the work is provided by the spectroscopy photon in agreement with the two-point-measurement scheme \cite{Talkner2007_Fluctuation}. As schematically depicted in Fig.~\ref{fig:introduction}b, the impurity is prepared in its non-interacting $\ket{\downarrow}$ state at temperature $T$ and transferred into the $\ket{\uparrow}$ state with strong impurity--bath interactions for the \textit{injection} protocol. %
For the reversed \textit{ejection} protocol, the Gibbs state is initialized by choosing a sufficiently long waiting time $t$ in the strongly interacting state, such that an equilibrium state is reached, see Fig.~\ref{fig:introduction}b \circled{3}.
We confirm the TCFT in two steps. 
First we show that the measured forward and backward probabilities reproduce the predicted functional form in Eq.~\eqref{eq:crooks} using $\Delta F$ as the only fit parameter. Then we compare the extracted $\Delta F$ with the corresponding free energy obtained from a microscopic theory. The simultaneous agreement over a broad range of interactions %
constitutes a demonstration of the TCFT in a strongly interacting many-body system.

The system under study is a mixture of an ultracold degenerate Fermi gas of around \num{1.8e5} spin-polarized \Li atoms that form the fermionic bath, with a small sample of \Cs atoms. The Cs impurities probe an almost homogeneous region of the Fermi sea with a local Fermi temperature  $T_\mathrm{F} \equiv E_\mathrm{F}/k_\mathrm{B} = \SI{1.5(2)}{\micro\kelvin}$, where the impurity density is about eight times smaller than that of Li, justifying the impurity treatment \cite{Baroni2024_Mediated, Cetina2016_Ultrafast, Schirotzek2009_Observation,Scazza2017_Repulsive}. 
Given such low impurity densities, it can safely be assumed that the system is thermalized at a temperature $T = \num{0.19(3)}\,T_\mathrm{F}$, independent of the internal impurity state (see Appendices A and C). The impurities can either be prepared in their internal Cs$\ket{\downarrow}$ state that is almost non-interacting with the surrounding fermions or in a strongly interacting state Cs$\ket{\uparrow}$. In the latter case, the dimensionless interaction parameter $1/(k_\mathrm{F}a)$ is tuned by adjusting the interspecies scattering length $a$ via a broad magnetic Feshbach resonance, where $k_\mathrm{F}$ denotes the Fermi momentum (see Appendix A). 

Following the proposal of Refs.~\cite{Heyl2012_Crooks, Cohen2012_Straightforward}, we determine the probability functions $P_\mathrm{F}$ and $P_\mathrm{B}$ using spectroscopy. To this end, we apply a weak spectroscopy pulse with frequency $\omega$, expressed relative to the bare Cs$\ket{\uparrow}-$~Cs$\ket{\downarrow}$ transition energy at $\hbar \omega=0$, and subsequently measure both Cs state populations ($\hbar$ is the reduced Planck constant). Taking the pulse properties into account, the relative population transfer provides a direct measure of the probability function when the approximations required for Fermi's golden rule are properly considered (see Appendix B and~\cite{supmat_thermo}). Note that this amounts to identifying the probability function with the spectral function $I(\hbar\omega)$ of the dressed impurity \cite{Massignan2026_Polarons, Parish2025_Fermi}, \textit{cf.}\ Ref.~\cite{KromRautenberg2026_spectroscopy}.
Thus, identifying the forward probability $P_\mathrm{F}$ with the injection spectrum, the backward probability $P_\mathrm{B}$ with the ejection spectrum, and the spectroscopy energy $\hbar \omega$ with the performed work $W$, we can directly apply Eq.~\eqref{eq:crooks} \cite{Heyl2012_Crooks}. An equivalent formulation for the specific case of a single impurity in a quantum bath 
has been derived in Refs.~\cite{Liu2020_RadioFrequency, Liu2020_Theory}.

The measured probability distributions are shown in Fig.~\ref{fig:introduction}b \circled{1} and \circled{2} as a function of impurity-bath interactions. 
The data at unitarity ($1/(k_\mathrm{F} a)=0$) is shown in detail in Fig.~\ref{fig:thermodyn}a together with an illustration of the analysis procedure.
Applying a smoothing to the measured injection spectrum (upper panel in Fig.~\ref{fig:thermodyn}a) and multiplying the resulting curve by $\mathrm{exp}[-\beta(W-\Delta F_\mathrm{fit})]$, one obtains the blue line in the lower panel of Fig.~\ref{fig:thermodyn}a. Here, $\exp(\beta \Delta F_\mathrm{fit})$ accounts for a global amplitude and is optimized by a least-squares fit. 
Similarly, multiplying the smoothed ejection spectrum by $\mathrm{exp}[+\beta(W-\Delta \tilde{F}_\mathrm{fit})]$ results in the orange line in the upper panel.

The observation that the functional form of the measured ejection spectra and the modified injection spectra (and vice versa) agree within the experimental uncertainties provides direct experimental evidence for the relation between the two spectra, %
a prerequisite to apply the TCFT to experimental data 
\footnote{This finding can also be viewed as a demonstration of the less general Kennard--Stepanov relation \cite{Kennard1918_Thermodynamics, stepanov1957universal} in the present system.}. This agreement is demonstrated for different interaction strengths in the SM~\cite{supmat_thermo}. Furthermore, as can be seen in Fig.~\ref{fig:introduction}b \circled{3}, the shape of the ejection spectra changes significantly during equilibration. This highlights that the TCFT \eqref{eq:crooks} would fail to describe the measured spectra if the equilibrium is not yet reached.

The values of $\Delta F$ resulting from this analysis are shown in Fig.~\ref{fig:thermodyn}b.
The systematic difference between $\Delta {F}_\mathrm{fit}$ and $\Delta \tilde{F}_\mathrm{fit}$ can be partially attributed to the finite spectroscopy resolution~\cite{supmat_thermo}.
The measured values follow the qualitative expectation for the free energy of a Fermi polaron (relative to the free Fermi sea) as a function of impurity-bath interactions: 
$\Delta F$ is small and negative for weak attraction and decreases smoothly through the strongly interacting regime. On the repulsive side of the Feshbach resonance, it then approaches the behavior of the universal dimer as the interaction is tuned towards the weakly interacting limit. %

For a quantitative comparison, we use the established framework of Fermi polaron theory \cite{Schmidt2018_Universal, Parish2025_Fermi,Massignan2026_Polarons}, specifically the fact that a heavy impurity is well described by a static scattering potential. This allows us to employ a finite-temperature generalization of Fumi's theorem (FT-Fumi) \cite{Liu2020_Theory}, which provides exact predictions of the free energy change $\Delta F$ for an infinitely heavy \footnote{At the experimental temperature and impurity-bath mass ratio our system is well described by a static-impurity theory \cite{KromRautenberg2026_spectroscopy}.} impurity~\cite{supmat_thermo}.
These predictions (black line in Fig.~\ref{fig:thermodyn}b) compare favorably to the experimentally determined $\Delta F$.  Despite small quantitative deviations, the overall agreement demonstrates the applicability of the TCFT for a heavy Fermi polaron.

Having gained access to the free energy, we can now embed it 
into the equation-of-state framework of a Fermi polaron \footnote{For complementary work on the equation of state of a Fermi gas, see Refs.~\cite{Navon2010_Equation, Nascimbene2010_Exploring}.}. In a grand canonical ensemble for the medium with fixed chemical potential $\mu$, $\Delta F$ contains contributions from the entropy change $\Delta S$, the excess number of bath atoms in the dressing cloud $\Delta N$, and interactions via \cite{Werner2008,Mulkerin2024, supmat_thermo}
\begin{align}
    \Delta F = -T \Delta S - \mu \Delta N - \frac{\hbar^2 C}{16 \pi m_r a} \quad.
    \label{eq:TD}
\end{align}
Here the last term contains the impurity-bath Tan contact $C$ together with the reduced mass $m_r$. The Tan contact connects short-range two-body correlations with macroscopic thermodynamic properties and characterizes interaction-dependent corrections to scale-invariant behavior \cite{TAN2008a, TAN2008b, TAN2008c}. 

\begin{figure}[h!]
    \centering
    \includegraphics[width=1\linewidth]{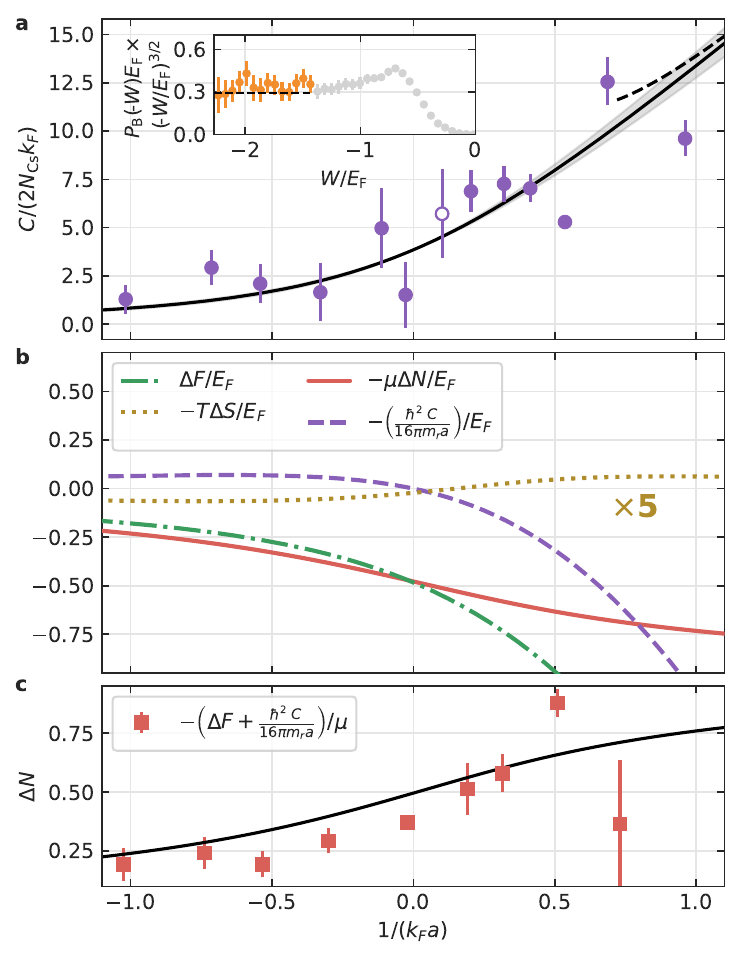}
    \caption{Equation of state of a Fermi polaron. Panel \textbf{a} shows the Tan contact, extracted from the $(-W)^{-3/2}$ tail of the ejection distribution as demonstrated in the inset near unitary interactions (open marker, error bars indicate the standard error of the mean). We normalize $C$ by the number of impurity atoms $N_\mathrm{Cs}$. The data is compared to the predictions of the FT-Fumi theory (solid line) and the dressed dimer limit at $T=0$ \cite{Massignan2011_Repulsive} %
    (dashed line).
    The gray band around the prediction represents the family of curves obtained by varying $E_\mathrm{F}$ within its experimental uncertainty.
    The error bars consider the standard deviation of the fit as well as systematic uncertainties~\cite{supmat_thermo}.  
    Panel \textbf{b} shows the theoretical predictions for all contributions to the equation of state, Eq.~\eqref{eq:TD}. Because the contribution of the entropy change (dotted line) is substantially smaller than the others, it is magnified fivefold for visibility. Neglecting the contribution from $T \Delta S$ in the following, we extract the excess number of bath atoms within the polaron dressing cloud $\Delta N$ from the  measured free energy difference $\Delta F$ and Tan contact $C$ (\textbf{c}). We use a weighted average of $\Delta F_\mathrm{fit}$ and $\Delta \tilde{F}_\mathrm{fit}$ (see Fig.~\ref{fig:thermodyn}) and treat their uncertainties using standard error propagation to obtain $\Delta F$. The chemical potential is $\mu=\num{0.97(1)}\;E_\mathrm{F}$. The results are compared to the FT-Fumi prediction (solid line). 
    The error bars are obtained by error propagation of $\Delta F$, $C$, and $\mu$.
    }
    \label{fig:deltaN}
\end{figure}

From Eq.~\eqref{eq:TD} the Tan contact can be directly obtained from $C  \propto [\partial \Delta F/\partial (1/a)]_{T,\mu}$ using $\Delta F$ extracted via the TCFT~\cite{supmat_thermo}. However, it can be measured more accurately by fitting the high-frequency tail of the ejection spectrum, as previously demonstrated for equal-mass Fermi polarons \cite{Yan2019_Boiling, Ness2020_Observation}.
Following the latter approach, we fit the universal $(-W)^{-3/2}$ asymptote of the ejection spectra \cite{supmat_thermo, Schneider2010, Braaten2010_ShortTime}. %
The resulting values are shown in Fig.~\ref{fig:deltaN}a, with an example of the asymptotic behavior presented in the inset.
We observe that the contact decreases towards weak negative (attractive) scattering lengths, while for small positive scattering lengths, it approaches the value for the dressed two-body bound state (``Fesh\-bach dimer'', dashed line). Overall we find good agreement with theoretical predictions using FT-Fumi (solid black line).

Fig.~\ref{fig:deltaN}b summarizes the different contributions to Eq.~\eqref{eq:TD} as deduced by FT-Fumi theory. Throughout the entire range of interactions, the entropy contribution to the equation of state remains small, $|T\Delta S| \ll |\mu\Delta N|$. Thus, we can determine $\Delta N$ directly from the free energy values extracted via the TCFT (see Fig.~\ref{fig:thermodyn}b) and the Tan contact (Fig.~\ref{fig:deltaN}a), as shown in Fig.~\ref{fig:deltaN}c. 
To our knowledge, the excess number of particles in the Fermi polaron dressing cloud has so far only been measured at unitarity in an equal-mass system \cite{Yan2019_Boiling}. %
Here, we obtain it for various values of the interaction parameter $1/(k_\mathrm{F}a)$. We find that it remains in the range $0\leq\Delta N\leq 1$ and increases largely monotonically from the attractive to the repulsive %
side of the resonance, consistent 
with the FT-Fumi prediction. 

Our results establish spectroscopy in conjunction with the TCFT as a versatile thermodynamic probe of quantum many-body systems, using the spectral response of impurities that are locally coupled to a quantum bath~\cite{Heyl2012_Crooks}. This method can be applied to other polaron systems, including semiconductor materials~\cite{Massignan2026_Polarons}, and might be extended to other quasiparticle systems. %
It provides direct access to equilibrium free energy differences and the equations of state, even in systems where obtaining such quantities has previously been elusive.
The underlying principle extends beyond the polaron paradigm: the key requirement is the identification of suitable observables that resolve the energy exchanges associated with a thermodynamic protocol \cite{Mazzola2013_Measuring, Naghiloo2020_Heat}.
Moreover, if one considers injection and ejection spectroscopy as strokes of a quantum heat engine~\cite{Cangemi2024_Quantum}%
, the spectral function directly encodes the full probability distribution of work. %
This would allow one to test their performance with regard to standard second-law bounds in the presence of correlations \cite{Aguilar2025_Corr}.

\FloatBarrier
\vspace{15 pt}

\textit{Note added:} In a recent paper, the Kubo-Thermalization correspondence is experimentally demonstrated for an equal-mass Fermi polaron by comparing the zero-crossing $\Delta_0$ of the steady-state magnetization of a continuously driven system with spectroscopic information from the short-time linear response~\cite{Huang2026_KuboThermalization}. We note that Eq.~(2) of Ref.~\cite{Huang2026_KuboThermalization} can be interpreted as the Jarzynski equality once $\hbar\Delta_0$ is identified with the free energy difference in that system. While, in general, the Jarzynski equality directly follows from the Tasaki-Crooks relation, Eq.~\eqref{eq:crooks}, the identification of $\hbar\Delta_0$ with the free energy difference is not implied by the Jarzynski or Tasaki-Crooks relations. Instead, it relies on the thermalization of the driven impurity with the bath, which is tested in Ref.~\cite{Huang2026_KuboThermalization}. Thus, their method of continuously driving a Fermi polaron represents an alternative way to determine the free energy difference, provided that the driven impurity thermalizes with the bath.

\paragraph*{Acknowledgments.}
We thank E.~Lutz for helpful comments on the manuscript, as well as D.~Jaksch and U.~Schwarz for insightful discussions on the TCFT.
Furthermore, we thank N.~Navon and H.~Zhai for clarifying the relation of their findings to our work.
We also thank M.~Drescher for discussions in the early stages of this project.
This work is funded by the Deutsche Forschungsgemeinschaft DFG (German Research Foundation) under Project-ID 273811115 – SFB 1225 ISOQUANT, and the Heidelberg Excellence Cluster STRUCTURES (EXC 2181/1 - 390900948). Support by the Heidelberg Center for Quantum Dynamics is gratefully acknowledged. M.R., T.K., and E.L. acknowledge support by the International Max Planck Research School for Quantum Dynamics in Physics, Chemistry and Biology (IMPRS-QD). R.S. is supported within the DFG scientific network `A(E)MP - Appearance of the Effective Mass in Polaron Models' (Grant No. 569490025), and M.R. acknowledges financial support from the German Academic Exchange Service (DAAD).

\FloatBarrier
\bibliography{main.bib}%

\section*{End Matter}

\paragraph*{Appendix A: Sample.}
Our system consists of \num{1.72(15)e5} (\num{1.77(15)e5}) \Li atoms for injection (ejection) in their second-to-lowest hyperfine state, at a temperature of $T=\num{0.19(3)} T_\mathrm{F}$. Less than \num{1e3} \Cs impurities are situated in an almost homogeneous region of the Fermi sea. We tune the interspecies scattering length $a$ between \Li and $\mathrm{Cs} \ket{\uparrow}$ using a broad Feshbach resonance at around $\SI{888.6}{\gauss}$ with a small effective-range parameter of $R^* = \SI{65.2}{\bohr} \ll 1/k_\mathrm{F} = \SI{3000(200)}{\bohr}$ \cite{Johansen2017_Testing} ($a_0$ is the Bohr radius), such that effective-range corrections can be neglected. Throughout the broad tuning range, \Li and $\mathrm{Cs} \ket{\downarrow}$ interact only weakly, with the associated scattering length remaining approximately constant at $\approx \SI{-41}{\bohr}$.
Details can be found in Ref.~\cite{KromRautenberg2026_exp}.

\paragraph*{Appendix B: Spectroscopy.}
The spectroscopy is performed using a Raman transition between the two lowest hyperfine states of $\mathrm{Cs} \ket{\uparrow} := \mathrm{Cs} \ket{F=3, m_F = 3}$ and $\mathrm{Cs} \ket{\downarrow} := \mathrm{Cs} \ket{F=3, m_F = 2}$. To avoid side-lobes in the spectra, we perform pulses with a Blackman-shaped temporal envelope \cite{Blackman1958_Measurement} with a duration of $\tau = \SI{372}{\micro \s}$ ($\tau = \SI{230}{\micro \s}$) for injection (ejection). These pulse lengths result in Fourier-limited spectral full width at half maximum of $\SI{4.42}{\kilo \hertz}$ ($\SI{7.15}{\kilo \hertz}$) for injection (ejection) which are significantly smaller than the Fermi energy $E_\mathrm{F}/h$. The maximal intensity during the Blackman-shaped pulse of the spectroscopy is characterized by the bare Rabi frequency $\Omega$ between the two Cs states in the absence of Li. For injection we choose $\Omega= 2 \pi \times \SI{3.2}{\kilo \hertz}$ and for ejection we increase the power from $\Omega = 2 \pi \times \SI{4.2}{\kilo \hertz}$ for small values of $1/(k_\mathrm{F}a)$ to $\Omega = 2 \pi \times \SI{12.8}{\kilo \hertz}$ for large values.
Before recording each injection and ejection spectrum, we measure the bare transition frequency between the two Cs states in the absence of Li. This measurement determines the magnetic field and, consequently, the scattering length $a$. All frequencies reported in this publication are referenced to this bare transition frequency.
Details can be found in Ref.~\cite{KromRautenberg2026_exp}.

The spectroscopic measurements are followed by state-selective imaging of both populations $N_\downarrow$ and $N_\uparrow$ of atoms in states $\mathrm{Cs} \ket{\downarrow}$ and $\mathrm{Cs} \ket{\uparrow}$, respectively. The power dependence of the transferred fraction $\alpha = N_f/(N_\uparrow + N_\downarrow)$, where $N_f = N_\uparrow$ ($N_\downarrow$)  for injection (ejection) spectroscopy, is recorded at the polaron peaks. Fermi's golden rule predicts a quadratic dependence of $\alpha \propto \Omega^2$. We observe this quadratic dependence for weak drives where $\alpha \lesssim 0.3$. For stronger drives, the transferred fraction starts to saturate, which we can correct for using the independence of the saturation on interaction strength~\cite{supmat_thermo}.

\paragraph*{Appendix C: Thermalization.}
The assumption of thermal equilibrium is based on thermalization measurements, in which the mixture reaches a steady state. In practice, we employ sympathetic cooling by holding the mixture at a moderate interaction strength of $\num{170}\,a_0$ for more than $\SI{500}{\milli \second}$.
This thermalization is identical for the injection and ejection spectra, for details see Ref.~\cite{KromRautenberg2026_exp}. 
We further ensure that the system has relaxed to its (thermally occupied) equilibrium state prior to ejection spectroscopy by introducing a waiting time in the strongly interacting state as exemplified in Fig.~\ref{fig:introduction}b \circled{3}. The waiting time increases from $\SI{3}{\milli\second}$ at small values of $1/(k_\mathrm{F}a)$ to $\SI{15}{\milli\second}$ at large values. In both cases, it is orders of magnitude longer than the characteristic Fermi timescale, $\tau_\mathrm{F} = \SI{4.9(6)}{\micro\second}$.

\end{document}


\title{Supplemental Material for \\ ``The Tasaki--Crooks fluctuation theorem for the heavy Fermi polaron''}

\author{Tobias Krom}%
\thanks{These authors contributed equally to this work.}
\author{Michael Rautenberg}
\thanks{These authors contributed equally to this work.}
\affiliation{%
 Physikalisches Institut, Universität Heidelberg, 69120 Heidelberg, Germany
}%
\author{Olivier Bleu}
\author{Eugen Dizer}
\affiliation{
 Institut für Theoretische Physik, Universität Heidelberg, 69120 Heidelberg, Germany
}%
\author{Eleonora Lippi}
\thanks{present address: Department of Physics and Research Center OPTIMAS, RPTU University Kaiserslautern-Landau, 67663 Kaiserslautern, Germany}
\affiliation{%
 Physikalisches Institut, Universität Heidelberg, 69120 Heidelberg, Germany
}%
\author{Tilman Enss}
\author{Richard Schmidt}
\author{Manfred Salmhofer}
\affiliation{
 Institut für Theoretische Physik, Universität Heidelberg, 69120 Heidelberg, Germany
}%

\author{Lauriane Chomaz}
\author{Matthias Weidemüller}%
\email{weidemueller@uni-heidelberg.de}
\affiliation{%
 Physikalisches Institut, Universität Heidelberg, 69120 Heidelberg, Germany
}%

\date{\today}

\maketitle

\tableofcontents

\section{Determination of the probability distribution}
\label{apx:extrapolationAndProbability}

\paragraph*{Desaturation of the transferred fraction.}
Each spectrum shown in the main text is recorded by measuring the transferred fraction $\alpha := N_f/(N_\uparrow + N_\downarrow)$, with $N_f = N_\uparrow$ ($N_\downarrow$) for injection (ejection), subsequent to a spectroscopy pulse (as detailed in Ref.~\cite{KromRautenberg2026_exp}). For weak spectroscopy pulses, Fermi's golden rule (FGR) predicts, for all interaction strengths, a quadratic dependence of the transferred fraction on the driving strength $\Omega$ of the spectroscopy pulse~\cite{Liu2020_Theory, Chen2026_Emergence}. Since a significant transferred fraction $\alpha$ is essential for a good signal-to-noise ratio, we use slightly stronger spectroscopy pulses but correct the data accordingly. In this section, we describe this correction, which we refer to as desaturation hereafter.

\begin{figure}
    \centering
    \includegraphics[width=0.8\linewidth]{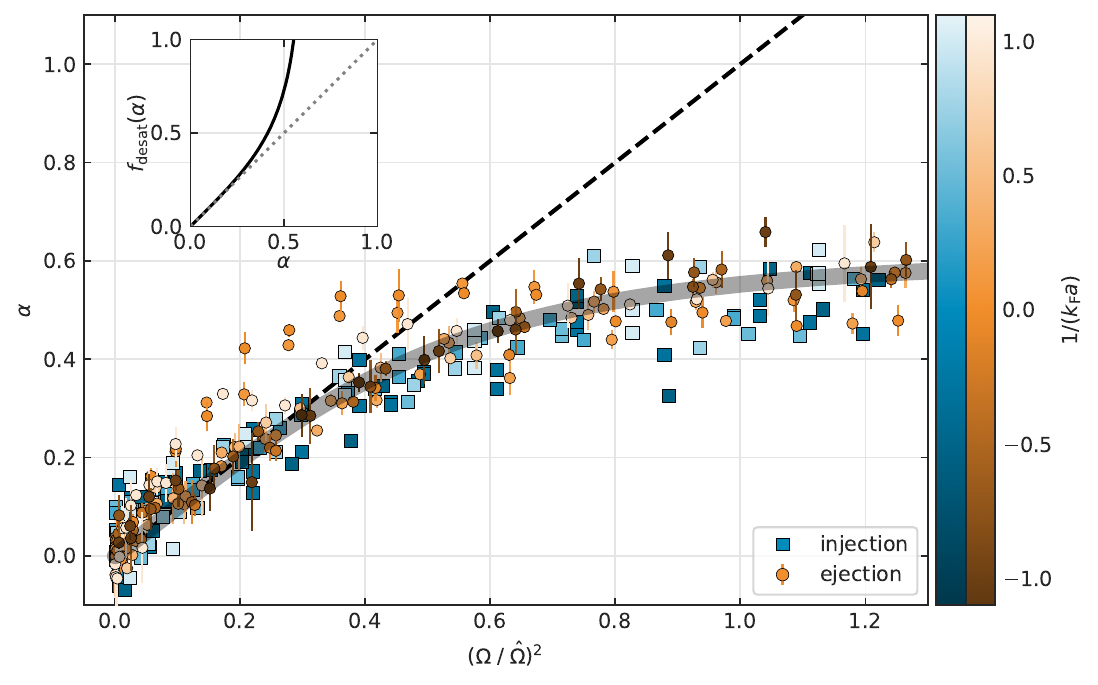}
    \caption{Data underlying the heuristic desaturation model. The figure shows the measured transferred fraction $\alpha$ as a function of the rescaled probe power $\Omega/\hat{\Omega}$ at the polaron peak. Each blue data point (injection) represents an individual measurement at an interaction strength parameter $1/(k_\mathrm{F}a)$ characterized by the color bar, while each orange data point (ejection spectroscopy) is the mean and standard deviation over typically three realizations at the given interaction. The rescaling factor $\hat{\Omega}$ changes for in- and ejection and depends on the interaction strength. The black dashed line displays the ideal quadratic dependence predicted by FGR $\alpha_\mathrm{FGR}$ and the gray broad solid line shows the fit used to characterize the heuristic desaturation model explained in the text. The inset shows the resulting desaturation function $f_\mathrm{desat}(\alpha)$ (black line).
    }
    \label{fig:correction}
\end{figure}

As an initial step, we subtract the background contribution from the measured transferred fraction $\alpha$ in the absence of a drive (in the case of injection spectroscopy, this step is not required). 
The desaturation relies on the measured dependence of the transferred fraction $\alpha$ on the driving strength. For several interaction strengths covering the full probing range, we performed measurements for both injection and ejection. In each case, we tune the spectroscopy frequency $\omega = W/\hbar$ to the polaron peak and measure the transferred fraction ${\alpha}$ as a function of $\Omega$. Following the predictions of FGR we consider only the values measured in the weak drive limit and align all curves on top of one another by rescaling the horizontal axes via a least-squares optimization routine. This procedure determines the interaction-dependent factor $\hat{\Omega}$ in the quadratic relation 
\begin{align*}
    {\alpha} \overset{(\Omega/\hat{\Omega}) \ll 1}{=} \left( {\Omega}/{\hat{\Omega}} \right)^2 \; .
\end{align*}
We find that the quadratic dependence predicted by FGR extends in our case up to ${\alpha} \approx 0.3$.  Remarkably, all data collapse onto a single curve not only in the weak-drive limit but across the entire probed range when plotted against the rescaled probing power $(\Omega/\hat{\Omega})^2$, as shown in Fig.~\ref{fig:correction}. 

This finding allows us to construct a desaturation function $f_\mathrm{desat}(\alpha)$, which corrects for the saturation effect and restores the quadratic dependence on the drive strength predicted by FGR. To this end we introduce the heuristic desaturation function
\begin{align}
    f_\mathrm{desat}(\alpha) = \frac{\alpha}{(1-(\alpha/C_0)^{C_1})^{1/C_1}} \; ,
    \label{eq:correction}
\end{align}
which is linear for small values of $\alpha$ and deviates from this behavior at larger $\alpha$, with the two free parameters $C_0$ and $C_1$ controlling this deviation.
To calibrate these free parameters of the heuristic desaturation function, we perform a least-squares fit, optimizing the inverse function $f^{-1}_\mathrm{desat}({\alpha}) = {\alpha}/(1+({\alpha}/C_0)^{C_1})^{1/C_1}$ to the measured data and obtain $C_0=\num{0.615(3)}$ and $C_1=\num{2.46(4)}$ (broad gray line).

We obtain all probability distributions presented in this work from measured transferred fractions, which we subsequently desaturate using the heuristic model in Eq.~\eqref{eq:correction}. It is worth noting that, in most measurements, the detected transferred fractions remain below $\num{0.5}$. %
Only at weak interactions, where the polaron peak width is comparable to the spectroscopic resolution, does the transferred fraction saturate significantly.

\paragraph*{Calculation of the probability distribution.}
Using Fermi's golden rule, the predicted transferred fraction $\alpha_\mathrm{FGR}$ is given by the convolution of the probability distribution $P_i= P_\mathrm{F}$ ($P_i = P_\mathrm{B}$) for injection (ejection) with the probe function, $S_\tau$
\begin{align}
    \alpha_\mathrm{FGR}(\omega) = \hbar \Omega^2 \int_{-\infty}^{+\infty} \frac{\mathrm{d}\omega'}{4} P_i(\hbar \omega') S_\tau(\omega-\omega') \quad ,
    \label{eq:trans_frac}
\end{align}
\noindent
where $\hbar \omega=W$ is identified by the work performed on the system, $\Omega$ indicates the driving strength \footnote{In our case of a time-dependent drive strength, we use the maximal drive strength during the pulse.}, and the spectroscopy pulse duration is $\tau$ 
\cite{Cohen2012_Straightforward,Liu2020_Theory, Chen2026_Emergence}.
The probability distributions are normalized to unity, $\int_{-\infty}^{\infty} \mathrm{d} W P_i(W) = 1$. 
The probe function $S_\tau (\omega) = |\int_0^\tau \mathrm{d}t \; s(t)\;\mathrm{exp}(\mathrm{i}\omega t)|^2$ sets the Fourier-limited spectral resolution given by the temporal pulse shape $s(t)=\Omega(t)/[\max_t\Omega(t)]$. %

The full width at half maximum of the probe function is $\SI{4.42}{\kilo \hertz}$ ($\SI{7.15}{\kilo \hertz}$) for injection (ejection), which is significantly smaller than the typical variation of the probability distribution, which is on the order of $E_\mathrm{F}= h \times \SI{32(4)}{\kilo \hertz}$.  This allows us to approximate $S_{\tau}(\omega)$ in Eq.~\eqref{eq:trans_frac} as narrow. Thus, it simplifies to
\begin{align}
    \alpha_\mathrm{FGR}(\omega) =  \frac{\hbar \Omega^2}{4} 2\pi\xi \tau \; P_i(\hbar \omega) \;,
    \label{eq:spec_fct}
\end{align}
where we introduced the dimensionless constant $\xi = 1/\tau \times \int_{-\infty}^\infty \mathrm{d}\omega' /(2 \pi)\; %
S_\tau(\omega') \approx 0.3 $ for the Blackman-shaped pulses used here.

To conclude, we calculate all probability distributions presented in this work by inserting the measured transferred fraction $\alpha$ into Eq.~\eqref{eq:correction} and using Eq.~\eqref{eq:spec_fct} to obtain the probability distribution $P_i(W)$ via
\begin{align}
    P_i(W=\hbar \omega) \; E_\mathrm{F}= f_\mathrm{desat}(\alpha(\omega)) \frac{4}{2\pi\xi} \frac{E_\mathrm{F}}{\hbar}\frac{1}{\Omega^2 \tau} \;.
    \label{eq:combined_extraction_fct}
\end{align}

A similar desaturation procedure is presented in Ref.~\cite{KromRautenberg2026_spectroscopy} based on predictions of a microscopic Fermi polaron theory, whereas in the present work we do not rely on any such model.

\section{Accessing the free energy and the Tasaki--Crooks fluctuation theorem in the experimental data}
\label{apx:all_analysis}
\subsection{Injection and ejection as forward and backward processes}
In this section we present the identification of the measured spectra to the process described by the Tasaki--Crooks fluctuation theorem (TCFT) explicitly.

According to Ref.~\cite{Cohen2012_Straightforward}, the probability functions of the TCFT are given by
\begin{subequations}
\begin{align}
P_{\mathrm{F}}(W) &= \sum_{n,m} \frac{\mathrm{e}^{-\beta E^{(1)}_n}}{Z_1}  P_{1 \rightarrow 2}(m|n)\,
\delta\!\left(W - \left(E^{(2)}_m-E^{(1)}_n\right)\right)\;,\\
P_{\mathrm{B}}(W)
&= \sum_{m,n} \frac{\mathrm{e}^{-\beta E^{(2)}_m}}{Z_2} P_{2 \rightarrow 1}(n|m)\,
\delta\!\left(W - \left(E^{(1)}_n-E^{(2)}_m\right)\right)\;.
\end{align}
\end{subequations}
The transition probabilities between the microstates are given by
\begin{align}
    P_{1 \rightarrow 2}(m|n) = \left|\bra{m^{(2)}}\hat{U}_{1 \rightarrow 2}\ket{n^{(1)} }\right|^2 \;,
\end{align}
where $\ket{n^{(1)}}$ ($\ket{m^{(2)}}$) are the eigenstates and $E^{(1)}_n$ ($E^{(2)}_m$) the eigenenergies of the Hamiltonian $\hat{H}_1$ ($\hat{H}_2$). Additionally, the partition functions $Z_1 = \sum \exp{(-\beta E^{(1)}_n)}$ and $Z_2 = \sum \exp{(-\beta E^{(2)}_m)}$ are introduced.
The operator $\hat{U}_{1 \rightarrow 2}$ brings the system from $\hat{H}_1$ to $\hat{H}_2$ by performing work $W$. The TCFT assumes microreversibility $P_{1 \rightarrow 2}(m|n) = P_{2 \rightarrow 1}(n|m)$.

To perform the identification, we choose $\ket{n}$ to be the microstates of the unperturbed medium (a Fermi sea in our case) including a single impurity and $\ket{m}$ to be the medium  which interacts with the impurity. We further choose
\begin{align}
    \hat{U}_{1 \rightarrow 2}&=\sum_{\mathrm{p}} \hat{d}^\dagger_{\mathrm{p},\uparrow}\hat{d}_{\mathrm{p},\downarrow}\;,
\end{align}
where $\hat{d}^\dagger_{\mathrm{p},\sigma}$ ($\hat{d}_{\mathrm{p},\sigma}$) is the creation (annihilation) operator of the impurity with momentum $\mathrm{p}$. The impurity is either non-interacting $\sigma=\downarrow$ with the surrounding medium or interacting $\sigma=\uparrow$. This choice fulfills the required condition $\hat{U}_{2 \rightarrow 1}=\hat{U}^\dagger_{1 \rightarrow 2} = \sum_{\mathrm{p}} \hat{d}^\dagger_{\mathrm{p},\downarrow}\hat{d}_{\mathrm{p},\uparrow}$. This results in
\begin{subequations}
\label{eq:p_polaron}
\begin{align}
    P_{\mathrm{F}}(\hbar \omega)=& \sum_{n,m, \mathrm{p}} \frac{\mathrm{e}^{-\beta  E^{(1)}_n}}{Z_1}  \left|\bra{m^{(2)}} \hat{d}_{\mathrm{p}\uparrow}^{\dagger}\hat{d}_{\mathrm{p}\downarrow} \ket{n^{(1)}}\right|^2 \delta(\hbar \omega - (E^{(2)}_{m} - E^{(1)}_{n})) \;, \label{eq:p_polaron_F} \\
    P_{\mathrm{B}}(\hbar \omega)=& \sum_{m,n, \mathrm{p}} \frac{\mathrm{e}^{-\beta  E^{(2)}_m}}{Z_{2}}  \left|\bra{n^{(1)}} \hat{d}_{\mathrm{p}\downarrow}^{\dagger}\hat{d}_{\mathrm{p}\uparrow} \ket{m^{(2)}}\right|^2 \delta(\hbar \omega - (E^{(1)}_{n} - E^{(2)}_{m}))\; \label{eq:p_polaron_B}
\end{align}
\end{subequations}
where we directly set $W=\hbar \omega$. The obtained Eq.~\eqref{eq:p_polaron} is identical to the results obtained by applying Fermi's golden rule to a single impurity in a medium probed by a radio-frequency field \cite{Liu2020_RadioFrequency}. This equivalence was originally introduced by Ref.~\cite{Heyl2012_Crooks} and Ref.~\cite{Cohen2012_Straightforward}.

\subsection{Data analysis routine and uncertainty treatment}
\label{apx:Data_analysis_uncertainty}
In ultracold-atom experiments, measurements are typically destructive, such that each shot requires a newly prepared realization of the system.
The properties of these realizations are expected to vary within the experimental uncertainties. We experimentally ensured that the conditions, e.g.~after the forward process and before the backward process, described by the Tasaki--Crooks fluctuation theorem (TCFT), coincide on average.

Because acquiring the presented full work probability distributions takes several hours for each interaction strength, the results may be influenced by multiple sources of noise. 
These are mainly the sample temperature, the number of bath atoms (which sets the Fermi energy), and the magnetic field (which adjusts the interspecies scattering length $a$). To account for fluctuations across different experimental realizations, each lasting approximately $\SI{20}{\second}$, as well as slow temporal drifts, the uncertainties of the essential parameters are determined from measurements spanning several hours as well.

In addition to the influence of fluctuations in the essential parameters, the outcome of each individual spectroscopy experiment is subject to uncertainties in determining the transferred fraction after each spectroscopy pulse. Details of the noise in the detection, the characterization measurements of the essential parameters mentioned above, and other aspects of the experiment are given in Ref.~\cite{KromRautenberg2026_exp}.
Under our conditions, we assume that the mentioned uncertainties are averaged out when a sufficient number of repetitions is recorded.

\subsubsection{Fitting routine}
\label{apx:the_procedure}
The comparison of the injection and ejection probability distribution discussed in the main text, as well as the extraction of the free energy is performed as described in the following. For ease of explanation, the following discussion addresses only the mapping of the injection to the ejection spectra. The reverse case follows analogously, as we discuss later. The analysis is always performed for one interaction strength $1/(k_\mathrm{F}a)$ and needs to be independently repeated for all interaction strengths studied in our experiment.

The \textbf{first} step of the routine is to smooth the injection and ejection data. This step is motivated by the prior knowledge that the spectral function cannot contain features sharper than the spectroscopic resolution, which therefore need to be filtered out. To this end, we apply a Gaussian filter to the measured transferred fraction $\alpha$, choosing its standard deviation to be $1.7$ %
times smaller than the Fourier-limited spectroscopic resolution, to avoid significant additional broadening of the data. In this process, the standard error of the mean for the smoothed data can be calculated. %
The Gaussian filter increases the effective number of data points contributing to the smoothed spectral function. While our measurements are typically recorded with five points for each value of $W$, the Gaussian filter also weights neighboring points, so that approximately 12 points contribute to each smoothed value.

\textbf{Secondly}, we calculate the probability distribution from the smoothed transferred fractions, following the procedure described in Section~\ref{apx:extrapolationAndProbability}. We apply the desaturation function only when the smoothed transferred fraction is at most $\num{0.58}$; data above this threshold are excluded from the analysis. This exclusion occurs only at weak interactions, where the spectrum exhibits a narrow peak.

As a \textbf{third} step, we multiply the injection spectrum by $\exp[-\beta(W-\Delta F_\mathrm{fit})]$, which defines the extracted ejection fitting function $f_{\mathrm{ext.\,ej.}}(W;\Delta F_\mathrm{fit})$, where $\Delta F_\mathrm{fit}$ is the only fit parameter. To ensure a sufficient signal-to-noise ratio of the initial spectrum before its exponential amplification, we consider only the range of the spectra where the transferred fraction is above a certain threshold $\alpha_\mathrm{thres}$. A more precise description of $\alpha_\mathrm{thres}$ is given in  the next section~\ref{apx:boot}, where we additionally vary this parameter and consider the resulting uncertainty. For the analysis shown in Fig.~2a in the main text, we choose $\alpha_\mathrm{thres} = 0.06$.
Finally, we determine $\Delta F_\mathrm{fit}$ by least-squares fitting to the smoothed ejection data, weighted by their standard errors of the mean.

\begin{figure}[t]
    \centering
    \includegraphics[width=0.8\linewidth]{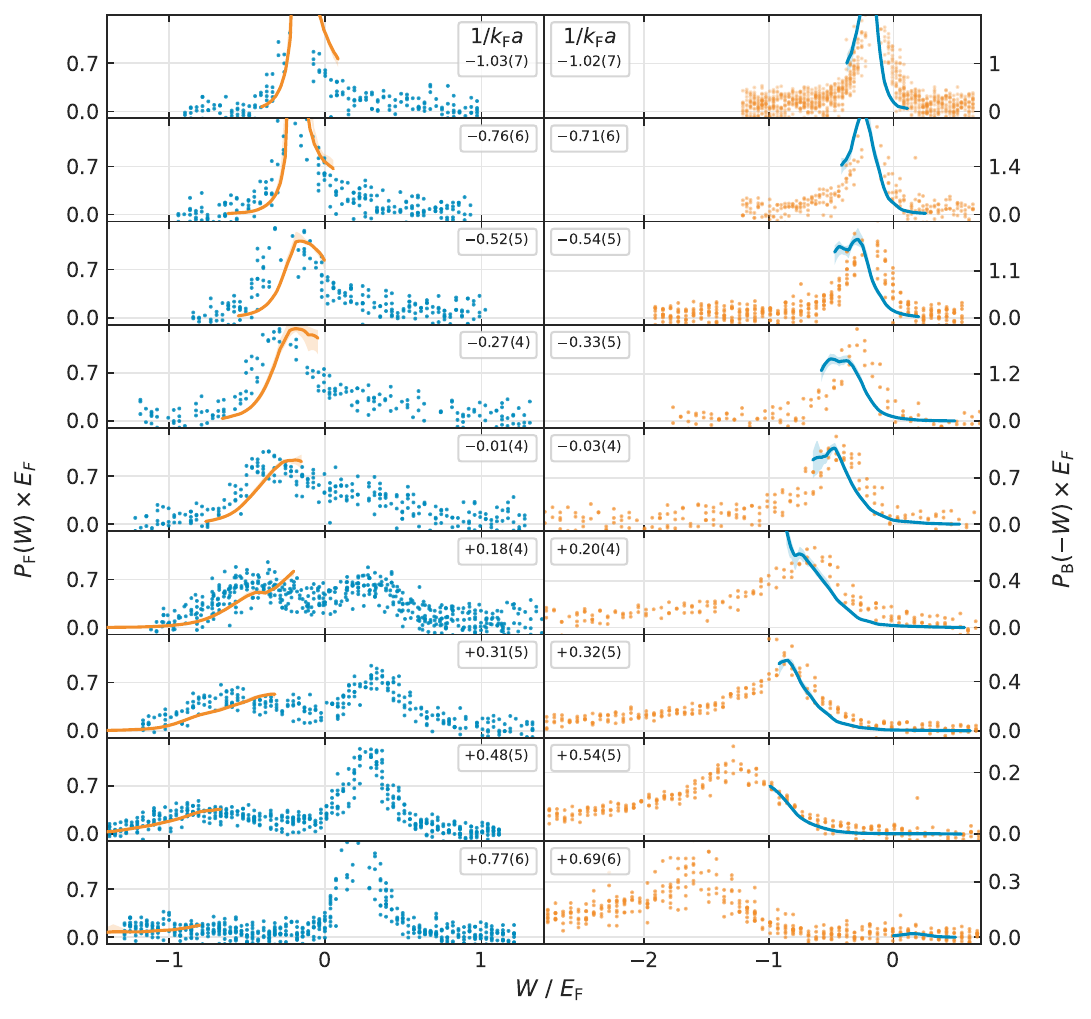}
    \caption{Extended data figure for Fig.~2 of the main text. Experimental test of the TCFT for different interaction parameters. The figure shows the probability distributions of the forward (injection, left) and backward process (ejection, right column). %
    Each data point represents a single measurement, while the lines show the corresponding different spectra with the corresponding transformation factors discussed in the text. The shaded areas mark uncertainty bands obtained as discussed in the text.
    }
    \label{fig:linecuts}
\end{figure}

For the reverse transformation, in which the ejection spectrum is mapped onto the injection spectrum, the transformation factor is adjusted to $\exp[\beta(W-\Delta \tilde{F}_\mathrm{fit})]$. To account for the increased noise in the ejection spectra, we raise the threshold to $\alpha_\mathrm{thres} = 0.1$. The fit parameter obtained from the reverse process is denoted by $\Delta \tilde{F}_\mathrm{fit}$. All considered spectra and their analysis are presented in Fig.~\ref{fig:linecuts}.

\subsubsection{Uncertainty estimations}
\label{apx:boot}
In this paragraph we estimate the uncertainty from three different sources. We consider the fluctuations of the measured transferred fraction, the uncertainty of the temperature in the transformation factors $\exp[-\beta(W-\Delta F_\mathrm{fit})]$  and $\exp[+\beta(W-\Delta \tilde{F}_\mathrm{fit})]$, and the dependence of the results on the considered range set by the minimally allowed transferred fraction. For ease of explanation, we discuss again only the mapping of the injection to the ejection spectra. The complementary analysis of mapping ejection to injection spectra follows analogously.

\paragraph*{Treatment of fluctuations and temperature uncertainties.} 
The recorded transferred fractions of the injection spectrum for each value of $W/E_\mathrm{F}$ are assumed to be $n_W$ samples taken from an underlying Gaussian distribution. As a best estimate, we further assume that the mean $\overline{\alpha}_W$ and standard deviation $\sigma_W$ of the recorded data coincide with those of the underlying Gaussian distribution. Using a bootstrapping method, we consider several hundred %
randomly generated possible outcomes that are taken from this underlying Gaussian distribution, process them identical to the measured data, and analyze the results as described in Sec.~\ref{apx:the_procedure}. In this process we keep the number of samples $n_W$ and the data resolution as in the experiment. 

To additionally consider the uncertainty of the measured temperature, we include one more step in the analysis and repeat the fitting process for different temperatures. Since the free energy is always in units of Fermi energies, we vary the reduced temperature $1/(\beta E_\mathrm{F}) = T/T_\mathrm{F}= \num{0.19(3)}$. 
For each bootstrapping realization $i$ and reduced temperature $(T/T_\mathrm{F})_j$, we determine $\Delta F_{\mathrm{fit},ij}$ by fitting $f_{\mathrm{ext.\,ej.},ij}(W;\Delta F_{\mathrm{fit},ij})$ to the ejection spectrum. The results for each temperature $(T/T_\mathrm{F})_j$ are weighted according to its expected probability set by the assumed Gaussian distribution.

As a final result of the combined fluctuation and temperature analysis, we consider statistics of the occurrence of the generated experimental outcomes. Specifically, we determine the mean and standard deviation of the observed free energy values $\Delta F_{\mathrm{fit},ij}$. We also consider all outcomes of $f_{\mathrm{ext.\,ej.},ij}(W;\Delta F_{\mathrm{fit},ij})$ for each value of $W$ and determine its mean and standard deviation; the shaded area in Fig.~2a in the main text and in Fig.~\ref{fig:linecuts} represent the error bands of one standard deviation above and below the mean.

\paragraph*{Variation of the considered range of the spectrum.}
We repeat the full analysis for different ranges of the spectrum. We exclude data points from the analysis whose transferred fraction, as originally measured, falls below the threshold $\alpha_\mathrm{thres}$ at the spectral edges (rejecting outliers).
We repeat the full analysis described above for ten values within a range of 0.1 (starting from $\alpha_\mathrm{thres} = \num{0.02}$ for injection and $0.05$ for ejection) transferred fraction. As expected, the corresponding results for the free energy depend typically only weakly on the threshold. To account for this variation, we take half of its spread as an error estimate and add it to the statistical standard deviation obtained above. The free energy shown in Fig.~2b of the main text corresponds to the weighted mean over all these realizations.

\subsection{Systematic uncertainties}

\begin{figure}
    \centering
    \includegraphics[width=1\linewidth]{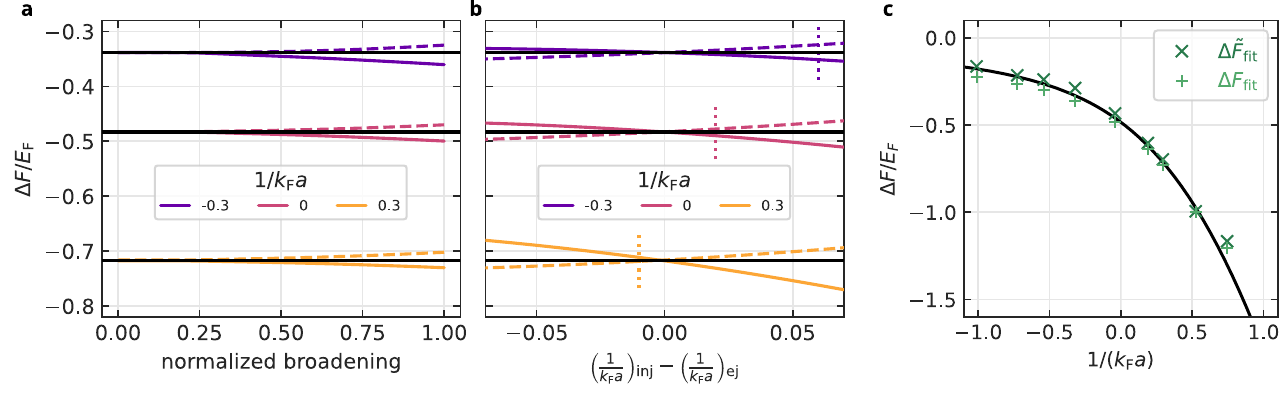}
    \caption{Systematic uncertainties in the determination of the free energy. We analyze the effect of two known systematic uncertainties on the determination of the resulting free energy. To this end, we consider predictions of the spectra using a functional determinant approach and introduce artificially different systematic errors. 
    \textbf{a} shows the result obtained if the calculated spectra are broadened, simulating a finite spectroscopy resolution. We tune the broadening of the injection and the ejection symmetrically to the value used in the experiment (defining the normalized value of 1).
    In \textbf{b} we use the same theoretical model and tune the interaction strength of the injection spectrum while keeping the interaction strength of the ejection spectra fixed to the value given in the legend. The dotted vertical lines symbolize the interaction strength difference used in the experiment for the respective interaction strength.
    In \textbf{a} and \textbf{b} the colored solid lines represent the results obtained from transforming the injection data to match the ejection data (accordingly labeled $\Delta F_\mathrm{fit}$) and the dashed line considers the reversed analysis (accordingly labeled $\Delta \tilde{F}_\mathrm{fit}$). The black solid lines mark the corresponding predictions of the FT-Fumi theory for the free energy.
    \textbf{c} combines both systematic effects and shows the simulated results, which are obtained by considering the experimental broadening and the difference between the injection and ejection interaction strength. The error bars represent one standard deviation arising from the temperature uncertainty of the experiment.
    }
    \label{fig:systematics}
\end{figure}

This section examines unavoidable systematic uncertainties in our measurement procedure. We estimate their expected impact using theoretical predictions for the heavy Fermi polaron.
To this end, we use the functional determinant approach (FDA), which considers a Fermi sea at finite temperature that scatters on a single infinitely heavy impurity \cite{Knap2012_TimeDependent, Schmidt2018_Universal, Wang2023_Functional}. Approximating the impurity as infinitely heavy is reasonable, since in our case the recoil timescale of the impurity $\tau_\mathrm{rec}/\tau_\mathrm{F} = 9 m_\mathrm{Cs}/(16m_\mathrm{Li})  \approx 12$ is significantly larger than the  time scale connected to the bath temperature $\tau_\mathrm{th}/\tau_\mathrm{F}= T_\mathrm{F}/T \approx 5$ (where we introduced the Fermi timescale $\tau_\mathrm{F} \equiv \hbar/E_\mathrm{F}$). FDA theory makes predictions on the full spectral function, which show good agreement with experiments with a large impurity mass \cite{Cetina2016_Ultrafast}.

\paragraph*{Influence of finite spectroscopy pulse durations.}
As detailed in Ref.~\cite{KromRautenberg2026_exp}, the applied spectroscopy has a Fourier-limited frequency resolution given by its pulse duration. This finite frequency resolution leads to a broadening of the measured spectral function, according to Eq.~\eqref{eq:trans_frac}. To estimate how this affects the extracted free energy difference, we consider the spectral functions calculated using FDA, introduce a phenomenological broadening, and repeat the analysis presented in section~\ref{apx:Data_analysis_uncertainty}. The range of the evaluation matches those typically used for the experimental data. Accordingly, in Fig.~\ref{fig:systematics}a  the broadening is tuned as a fraction of the experimental Fourier-limited spectral full width at half maximum of $\num{0.14} E_\mathrm{F}$ ($\num{0.22} E_\mathrm{F}$) for injection (ejection). As expected, the FDA analysis coincides with the FT-Fumi predictions in the non-broadened case. If the FDA predictions are broadened, the extracted results deviate significantly for all interactions, in a manner comparable to the experimental observations. Interestingly, the exact free-energy values lie between the two values obtained using both extraction methods. The expected uncertainty of the measured free energy difference arising from this systematic effect is on the order of $\sim 0.05 E_\mathrm{F}$.

\paragraph*{Influence of variations in the interaction strength.}
The mean values of the interaction strengths used in the experiment for injection and ejection only coincide approximately (see Fig.~\ref{fig:linecuts}). In the following we analyze the amount of systematic uncertainty arising from this mismatch. Therefore, we change the interaction strength at which an individual injection FDA spectrum is calculated and compare it to an ejection FDA spectrum at a fixed interaction strength. The systematic uncertainty arising from this mismatch in interaction strength clearly depends on $1/(k_\mathrm{F}a)$ (see Fig.~\ref{fig:systematics}b). 
Based on this analysis, we find that deviations of up to $0.1 E_\mathrm{F}$ are expected if the mismatch between the injection and ejection interaction parameter is large. This shows that a significant amount of the deviation between $\Delta F_{\mathrm{fit}}$ and $\Delta \tilde{F}_{\mathrm{fit}}$ may be attributed to this mismatch in the experimental data.
Notably, the true value lies between the two values obtained from the respective extraction methods.

\paragraph*{Comparison to the experimentally observed systematics.}
To understand possible sources for the measured difference between $\Delta F_{\mathrm{fit}}$ and $\Delta \tilde{F}_{\mathrm{fit}}$ we focus on the combined effect of the two  aforementioned systematic uncertainties and simulate the experiment using the experimental broadening parameters and the experimental interaction-strength mismatch. Note that, depending on the specific case, these two effects may either cancel or reinforce each other. We consider all measured interaction strengths and restrict the analysis to the spectral range used in the experiment. The results are summarized in Fig.~\ref{fig:systematics}c. The outcome shows that the two effects partially add up or cancel out, while the true result typically stays between the two extracted values. In the experiment, we find a mean difference between $\Delta F_{\mathrm{fit}}$ and $\Delta \tilde{F}_{\mathrm{fit}}$ of $0.13 E_\mathrm{F}$ across all measurements, whereas the simulation predicts a mean difference of $0.05 E_\mathrm{F}$.

Thus, the measured difference between $\Delta F_{\mathrm{fit}}$ and $\Delta \tilde{F}_{\mathrm{fit}}$ can be explained to a considerable extent by the finite spectral resolution and the mismatch in interaction strength. We expect the remaining discrepancy to result from uncertainties in the relation between the measured transferred fraction and the extracted probability distribution.

\subsection{Limitations of an alternative $\Delta F$-extraction method}

\begin{figure}
    \centering
    \includegraphics[width=1\linewidth]{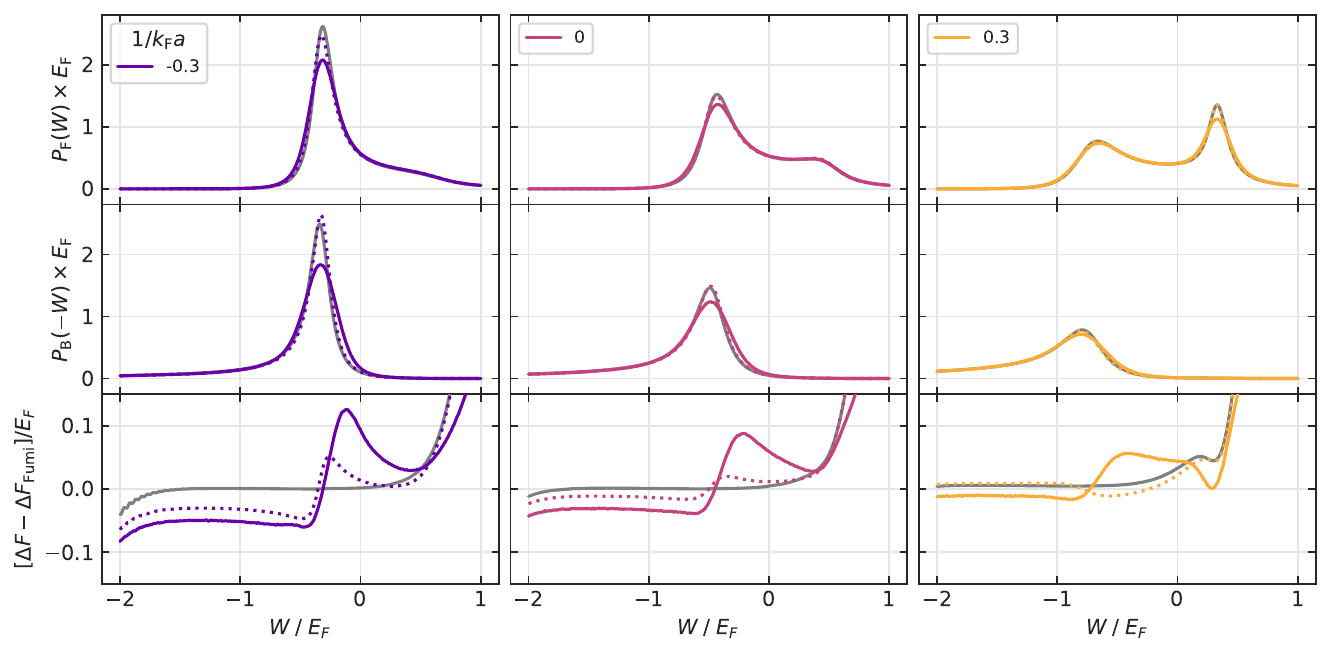}
    \caption{{Alternative free-energy determination via the TCFT, modeled by the FDA.} Work spectra from the functional determinant approach (FDA) at $T/T_\mathrm{F}=0.2$ for three exemplary interaction strengths (columns), for injection (top row) and ejection (middle row). Bottom row: $\Delta F$ evaluated via Eq.~\eqref{eq_appendix:TCFT_log}, shown relative to the finite-temperature Fumi (FT-Fumi) prediction. Gray solid lines: FDA predictions at the indicated interaction strengths. %
    Colored dotted lines: FDA predictions using the slightly different interaction strengths realized for injection and ejection experiments, cf.\ Fig.~\ref{fig:linecuts}. Colored solid lines: additionally convolved with the experimental spectroscopic resolution.}
    \label{fig:TCFT_alternative_extraction}
\end{figure}

In principle, there is a more direct method to obtain the free-energy difference $\Delta F$ without relying on the fitting routine described above. To this end, the Tasaki--Crooks fluctuation theorem (TCFT) can be rewritten as
\begin{align}
 \Delta F = \frac{1}{\beta}\ln\!\left[ \frac{P_{\mathrm{B}}(-W)\, e^{\beta W}}{P_{\mathrm{F}}(W)} \right] ,
 \label{eq_appendix:TCFT_log}
\end{align}
providing the free energy $\Delta F$ for each value of work $W$. If the TCFT is fulfilled, the resulting $\Delta F$ must be independent of $W$.

To showcase the limitations of this method when applied to experimental data, 
we numerically %
calculate the injection and ejection spectra of an infinitely heavy Fermi polaron using the functional determinant approach (FDA) at $T/T_\mathrm{F}=0.2$. After showing that in principle this method works for the ideal case, we will model two effects that limit its applicability to experimental data: a slight mismatch of interaction parameters between injection and ejection spectra and a finite spectral resolution.   
In Fig.~\ref{fig:TCFT_alternative_extraction} we first compare the theory spectra for the ideal case (gray lines) calculated for the three interaction strengths indicated in the legends. We find a constant $\Delta F$ over a broad range of $W$ (bottom panels), in agreement with the FT-Fumi predictions. 
This agreement confirms the expected consistency of FDA and FT-Fumi calculations, both assuming a static impurity at the same finite temperature. 
The remaining deviations in some regions stem from finite numerical precision, which is critical here due to the exponential factor $\exp({\beta W})$. 

In contrast, accounting for a small mismatch between the interaction strengths of injection and ejection spectra already leads to a pronounced $W$-dependence of the extracted $\Delta F$, as evident from the colored dotted lines in Fig.~\ref{fig:TCFT_alternative_extraction}: %
For each indicated interaction strength, the injection and ejection spectra are calculated at the nearest values available in the respective data sets, where the experiments were performed (cf. Fig.~\ref{fig:linecuts}).
Finally, the $W$-dependence is further amplified by the finite spectral resolution of the experiment (colored solid lines).

In conclusion, this analysis of the expected systematic deviations demonstrates that Eq.~\eqref{eq_appendix:TCFT_log} is not the preferred method for extracting the free energy $\Delta F$ from our experimental data. A constant $\Delta F$ is difficult to observe experimentally, particularly as only a narrow range of $W$ is accessible at the given noise level.

\section{Experimental determination of the Tan contact}
\label{apx:Tan}
\paragraph*{Determination of the Tan Contact from the high-frequency tail of the ejection spectrum.}
The results on the Tan contact $C$ shown in Fig.~3a in the main text are obtained by fitting the high-frequency tail at large negative W of the ejection spectra $P_\mathrm{B}(-W)$. In this limit, the response is given by
\begin{align}
    P_\mathrm{B}(-W) \; E_\mathrm{F}\overset{W \ll - E_\mathrm{F}}{=} \frac{1}{2 \pi^2} \sqrt{\frac{m_\mathrm{Li}}{m_\mathrm{r}}} \frac{C}{2N_\mathrm{Cs} k_\mathrm{F}} \left(\frac{E_\mathrm{F}}{-W}\right)^{3/2}
    \label{eq:Tan_contact_tail}
\end{align}
with the reduced mass $m_\mathrm{r}=m_\mathrm{Li} m_\mathrm{Cs}/(m_\mathrm{Li}+m_\mathrm{Cs})$ \cite{Schneider2010, Braaten2010_ShortTime,  Yan2019_Boiling, Ness2020_Observation}. To determine the range where the least-squares fit is applied, we performed a numerical simulation of the spectrum of an infinitely heavy impurity using the functional determinant approach at the experimental temperature \cite{Knap2012_TimeDependent, Schmidt2018_Universal, Wang2023_Functional, Drescher2024_Bosonic}. The error bars in Fig.~3a consider the uncertainty of the fit as well as the uncertainty of the background correction mentioned in Sec.~\ref{apx:extrapolationAndProbability}. To estimate the influence of the background correction, the extraction of the Tan contact is repeated according to Eq.~\eqref{eq:Tan_contact_tail} for different values of the background correction within its standard deviation. The presented error bars show the minimal and maximal value of the Tan contact obtained from this treatment in addition to the standard deviation of the least-squares fit.

\begin{figure}
    \centering
    \includegraphics[width=0.65\linewidth]{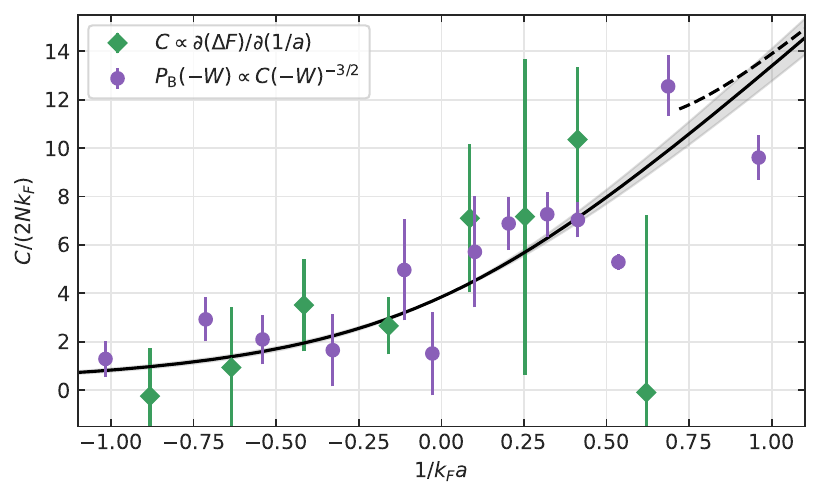}
    \caption{Consistency check of the Tan contact measurements. We reproduce Fig.~3a of the main text, i.e. the Tan contact extracted from the $(-W)^{-3/2}$ tail of the ejection spectrum (purple markers) and the predictions obtained using FT-Fumi calculations (black line). Additionally, this is compared to the extracted Tan contact from the measured free energy $\Delta F$ using Eq.~\eqref{eq:derivativeTan} (green diamonds).  
    }
    \label{fig:tan_contact_both}
\end{figure}

\paragraph*{Alternative determination of the Tan contact using the derivative of the free energy $\Delta F$ difference.}
As a consistency check across measurements, we determine the Tan contact from the free-energy difference $\Delta F$ extracted by the TCFT. Specifically, we use the equation of state in Eq.~(2) of the main text and take the derivative 
\begin{align}
    C =-\frac{8\pi m_r}{\hbar^2}\left(\frac{\partial \Delta F}{\partial (1/a)}\right)_{T,\mu}
    \label{eq:derivativeTan}
\end{align}
of the experimental data presented in Fig.~2b, which indeed comprises a dataset at fixed temperature $T$ and chemical potential $\mu$ within the experimental uncertainties. To perform this derivative, we use the weighted mean of the obtained parameters $\Delta F_\mathrm{fit}$ and $\Delta \tilde{F}_\mathrm{fit}$ for each interaction strength and calculate the uncertainty using error propagation. The results (green diamonds) are shown in Fig.~\ref{fig:tan_contact_both} together with the experimental data and theory already shown in the main text. The error bars are obtained by considering all possible results within the standard deviation of the neighboring data points. 
As expected, determining the Tan contact from the derivative of the free energy difference is less accurate than extracting it from the tail of the ejection spectrum, but both results are consistent. We emphasize that this constitutes a further demonstration of how the TCFT can be used to extract thermodynamically relevant quantities from a quantum many-body system.

\section{Thermodynamic properties and $\Delta F$} \label{apx:derivation_eq1}
In this section, we provide further details on how Eq.~(2) of the main text can be derived.
We consider a single impurity immersed in a medium, and $\Delta F=F-F_0$ denotes the difference between the free energy $F$ of the system in the presence of impurity-medium interactions and the free energy $F_0$ for the case without impurity-medium interactions. 
In the grand canonical ensemble for the medium, $\Delta F$ depends on the medium chemical potential $\mu$, on the temperature $ T$ and on the scattering length $a$ which characterizes the impurity-medium interactions.

The partial derivatives of $\Delta F$ with respect to these variables are related to physical quantities
\begin{subequations}\label{eq:thermorelations}
 \begin{align} 
  \Delta S &=-\left(\frac{\partial \Delta F}{\partial T}\right)_{\mu,1/a},\\
   C &=-\frac{8\pi m_r}{\hbar^2}\left(\frac{\partial \Delta F}{\partial (1/a)}\right)_{T,\mu},\\
     \Delta N &=-\left(\frac{\partial \Delta F}{\partial \mu}\right)_{T,1/a}.
\end{align}
\end{subequations}

Here, $\Delta S$ corresponds to the change of entropy of the system and 
$C$ is the Tan contact parameter \cite{TAN2008a,TAN2008b,TAN2008c}. 
$\Delta N$, in turn, corresponds to the excess number of atoms in the dressing cloud surrounding the impurity \cite{Massignan2005}. %
As such, it is relevant for strongly imbalanced systems, and it is a characteristic of polarons which is also well-defined for arbitrarily strong interactions \cite{Massignan2011_Repulsive,Gievers2024_Probing,Massignan2026_Polarons}. For instance, $\Delta N $ plays an important role in determining the polaron-polaron quasiparticle interactions at low temperatures \cite{Yu2010,YuPethick2012,Baroni2024_Mediated,Paredes2024}. It was also shown to be directly involved in the connection between the different polaron interaction strengths that can be obtained under distinct medium constraints \cite{Levinsen2026_Role}.

As mentioned above, $\Delta F$ depends on $\mu, ~T$ and $a$. Using dimensional analysis \cite{Werner2008,Mulkerin2024} allows one to find the relation
 \begin{align} \label{eq:Fdiman}
    \Delta F =\left(T\partial_T +\mu \partial_\mu +\frac{1}{2a}\partial_{(1/a)}\right) \Delta F .
\end{align}
Combining this relation with Eqs.~\eqref{eq:thermorelations}, one immediately obtains Eq.~(2) of the main text
 \begin{align} \label{eq:Fthermo}
\Delta F =-T\Delta S -\mu \Delta N -\frac{\hbar^2 C}{16\pi m_r a}   . 
\end{align}

We note that in the limit of zero temperature, $ \Delta F $ can be identified with the polaron ground state energy leading to
 \begin{align} \label{eq:Fthermo0T}
    \Delta F|_{T=0} \equiv E_{\text{pol}}= -E_F \Delta N -\frac{\hbar^2 C}{16\pi m_r a},
\end{align}
where we used the fact that $\mu=E_F$ at $T=0$ when the medium is an ideal Fermi gas.
Eq.~\eqref{eq:Fthermo0T} agrees with the Fermi polaron result of Ref.~\cite{Massignan_2012} and implies that, at zero temperature, knowing $E_{\text{pol}}$ and $C$ allows one to directly deduce $\Delta N$.

To obtain Eq.~\eqref{eq:Fthermo} above, we made no assumptions on the nature of the impurity or of the bath apart from the fact that their interactions are short-ranged and characterized by the $s$-wave scattering length $a$.
In the next section, we explain how the different quantities entering  Eq.~\eqref{eq:Fthermo} can be calculated for an infinitely heavy impurity in a three-dimensional Fermi gas.

\section{Fumi's theorem}
\label{apx:Fumi}

In this Section, we explain how the different quantities appearing in \eqref{eq:Fthermo} can be explicitly calculated for an infinitely heavy impurity immersed in a Fermi medium using a generalization of Fumi's theorem \cite{Fumi1955} to finite temperature. As shown in the main text, the results of this theory are found to match the independent experimental measurements of $\Delta F $ and $C$.

For an infinitely heavy impurity, where the reduced mass $m_r$ reduces to the mass $m$ of the bath atoms, we can calculate $\Delta F$ exactly by using the extension of Fumi's theorem to finite temperature introduced in Ref.~\cite{Liu2020_Theory}
\begin{align} %
    \Delta F &=-\int_0^{\infty} dE \, n_F(E) \frac{\delta_0(E)}{\pi} %
    +\theta(a)\int_0^{1/a} d(1/\tilde{a}) \, n_F(\tilde{\epsilon}_{B}) \frac{ \partial \tilde{\epsilon}_{B}}{\partial(1/\tilde{a}) }.  \label{eq:F_Fumi}
\end{align}
Here, $\delta_0$ denotes the $s$-wave phase shift which is related to the scattering length as $k\cot \delta_0(k)=-1/a$ (we choose the solution such that it is continuous with $\delta_0\in [0,\pi]$ across the resonance) where $k$ is the scattering momentum, and we have introduced the Fermi-Dirac distribution $n_F(E)=1/(e^{\beta (E-\mu)}+1)$ and the binding energy $\epsilon_B=-\hbar^2/(2ma^2)$. The tildes in the second integrand signify that the corresponding terms are evaluated at the scattering length $\tilde{a}$.

Combining Eq.~\eqref{eq:F_Fumi} with the thermodynamic relations \eqref{eq:thermorelations} introduced above allows one to calculate the entropy, the contact and the excess particle number in the dressing cloud. Explicitly, one finds
\begin{subequations} \label{Eq._thermo_param_Fumi}
\begin{align} %
\Delta S &=\int_0^{\infty} dE \, n_{F,T}(E) \frac{\delta_0(E)}{\pi} %
-\theta(a)\int_0^{1/a} d(1/\tilde{a}) \, n_{F,T}(\tilde{\epsilon}_{B}) \frac{ \partial \tilde{\epsilon}_{B}}{\partial(1/\tilde{a}) },\\ %
  C &=8\frac{m}{\hbar^2} \int_0^{\infty} dE ~ n_F(E) \frac{\sqrt{2mE/\hbar^2}}{2mE/\hbar^2+a^{-2}} %
  -8\pi \frac{m}{\hbar^2} \theta(a) n_F(\epsilon_{B}) \frac{ \partial \epsilon_{B}}{\partial(1/a) },\\ %
\Delta N &=\int_0^{\infty} dE \, n_{F,\mu}(E) \frac{\delta_0(E)}{\pi} %
-\theta(a)\int_0^{1/a} d(1/\tilde{a}) \,n_{F,\mu}(\tilde{\epsilon}_{B}) \frac{ \partial \tilde{\epsilon}_{B}}{\partial(1/\tilde{a}) }, \label{eq:dNFumi}
\end{align}
\end{subequations}
where we used the notation  $n_{F,T}$, and $ n_{F,\mu}$ to denote the partial derivatives of the Fermi distribution with respect to $T$ and $\mu$. 
In practice, these equations are supplemented by the number equation for the Fermi medium, which relates the chemical potential $\mu $ to the medium density $n=k_F^3/(6\pi^2)$.

\begin{figure}[tbp] 
   \includegraphics[width=1\linewidth]{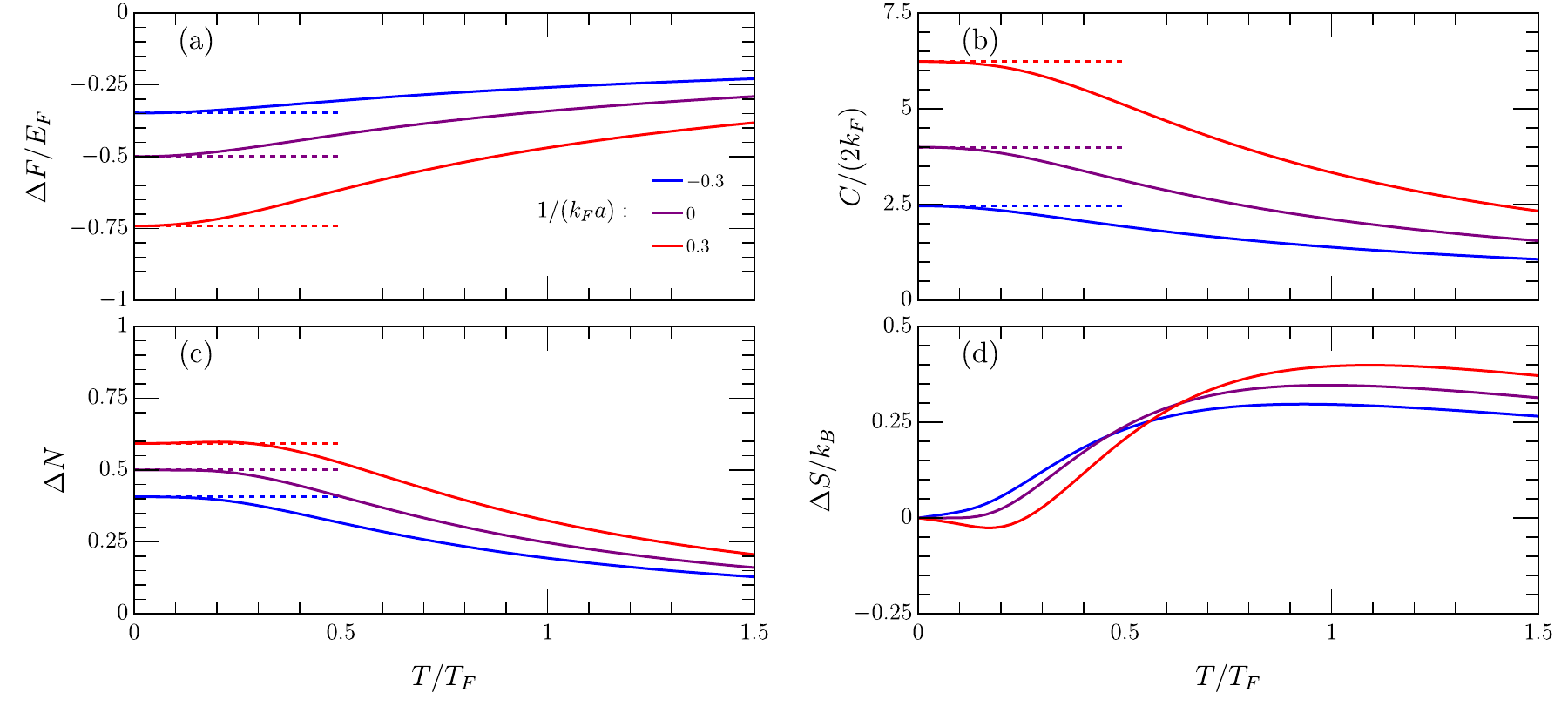}
\caption{Calculated thermodynamic properties for the infinitely heavy impurity as a function of temperature. (a) Free energy change $\Delta F$, (b) Tan contact parameter $C$,  (c) excess number of atoms in the dressing cloud $\Delta N$, (d) entropy change $\Delta S$. The different colors show different values of $1/(k_Fa)={-0.3,0,0.3}$. The dashed lines show the $T=0$ analytical results given in Eqs.~\eqref{eq:Fumi0T_dF} and \eqref{eq:Fumi0T_CdN}.}
\label{fig:thermo}
\end{figure}

The theoretical results presented and compared with the experimental observations in the main text are calculated using the above set of equations at the temperature $T/T_F=0.2$. 
To complement the results shown in the main text, we present in Figure~\ref{fig:thermo} the dependence of the different thermodynamic quantities on temperature for three different values of $1/(k_Fa)$. 
As evident from Fig.~\ref{fig:thermo}(a), $\Delta F$ decreases as one goes from the attractive to the repulsive side of the resonance and it increases with temperature.
At the same time, we see that the Tan contact and $\Delta N$ shown in panels (b) and (c) decrease with temperature.  In panel (d), we can observe that while $\Delta S$ is always positive at large temperature, its low temperature behavior depends on the sign of the scattering length $a$.
Finally, we note that, although the different quantities depicted in Fig.~\ref{fig:thermo} vary with temperature, their values at $T\simeq 0.2 T_F$ remain relatively close to their zero-temperature limit derived in the next paragraph.

\subsection*{Zero-temperature limit}
For completeness, we also include the results of Fumi's approach in the limit of zero temperature. In this case, as mentioned earlier, $\Delta F|_{T=0}$ is directly related to the ground state energy.
This limit is of particular interest because %
Fumi's theorem yields analytical results that can be directly compared with the perturbative polaron and dressed-molecule ground states in the BCS and BEC limits.

Specifically, we obtain the exact ground-state energy \cite{Combescot2007_Normal}
\begin{align} %
    \Delta F|_{T=0}    & =-\frac{E_F}{\pi}\left[\left(1+\frac{1}{(k_F a)^2}\right) \arctan\left(\frac{1}{k_F a}\right)+\frac{1}{k_F a}\right]%
    -\frac{E_F}{2} \left(1+\frac{1}{(k_F a)^2}\right), \label{eq:Fumi0T_dF}
\end{align}

In the limit where $-\frac{1}{k_Fa}\gg1$ or $\frac{1}{k_Fa}\gg1$, this expression reduces to
\begin{align}  \label{eq:F_Fumi0Tasymp}
    \Delta F|_{T=0}\simeq \begin{cases}
    \frac{2}{3\pi} k_F a E_F , ~~\frac{-1}{k_Fa}\gg1\\
\left( -\frac{1}{(k_F a)^2} -1+ \frac{2}{3\pi} k_F a\right)E_F , ~~\frac{1}{k_Fa}\gg1 \end{cases}.
\end{align}
We note that the above asymptotic results are consistent with the known polaron and dressed molecule energies for an impurity with finite mass in the corresponding limits \cite{Massignan2011_Repulsive} 
\begin{subequations} \label{eq:asymptotics}
\begin{align} 
   E_{\text{pol}}&\simeq \frac{2\pi \hbar^2 a}{m_r}n=\frac{m}{m_r}\frac{2}{3\pi} k_F a E_F,
   \\ %
   E_{\text{mol}}&\simeq -\frac{\hbar^2}{2m_r a^2}-E_F+\frac{2\pi \hbar^2 a_3}{m_3}n %
=\left(-\frac{m}{m_r} \frac{1}{(k_Fa)^2}
-1 +\frac{m}{m_3}\frac{2}{3\pi} k_F a_3\right) E_F,%
\end{align}
\end{subequations}
where in the second line $m_3=m (m+m_I)/(2m+m_I)$, with $m_I$ the impurity mass, denotes the reduced mass between a dimer and a medium particle and $a_3$ is the effective dimer-medium particle scattering length. We can see that Eq.~\eqref{eq:asymptotics} reduces to Eq.~\eqref{eq:F_Fumi0Tasymp} in the limit $m_I\rightarrow \infty$ since $m_r,m_3\rightarrow m$ and $a_3\rightarrow a$ in this limit \cite{Petrov2003}. The fact that Eq.~\eqref{eq:Fumi0T_dF} captures both limits highlights that there is no polaron-molecule transition for the exact ground state of an infinitely heavy impurity immersed in a Fermi gas at $T=0$ (see also \cite{Chen2025_MassGap}). %

Combining Eq.~\eqref{eq:Fumi0T_dF} with the thermodynamic relations \eqref{eq:thermorelations} allows one to obtain an analytic formula for the contact and the dressing cloud for a static impurity at $T=0$
\begin{subequations} \label{eq:Fumi0T_CdN}
  
\begin{align} 
   C |_{T=0}/k_F&=\frac{4\pi}{k_F a} +8 \left[1+\frac{1}{k_Fa}\arctan\left(\frac{1}{k_Fa}\right)\right],\\
\Delta N|_{T=0} &=\frac{1}{2} +\frac{1}{\pi}\arctan\left(\frac{1}{k_Fa}\right). \label{eq:dN0T}
\end{align}
\end{subequations}
We note that Eq.~\eqref{eq:dN0T} agrees with the result obtained from Fumi's theorem at $T=0$ in Ref.~\cite{Gievers2024_Probing}.
As for the energy discussed above, these expressions capture the molecular limit when $\frac{1}{k_Fa}\gg1$ and the polaron mean-field limit when $-\frac{1}{k_Fa}\gg1$. In particular, when $\frac{1}{k_Fa}\gg1$, one has $\Delta N|_{T=0} \simeq 1- k_F a/\pi $ which agrees with the molecular result of Ref.~\cite{Massignan2011_Repulsive} in the limit of an infinitely heavy impurity.

\FloatBarrier
\bibliography{main.bib}%